\documentclass[aps,prc,twocolumn,superscriptaddress,floatfix,longbibliography]{revtex4-2}
\usepackage{graphicx}
\usepackage{amsmath,amssymb}
\usepackage{xcolor}
\usepackage{xspace}
\usepackage[colorlinks=true,linkcolor=blue,citecolor=blue,urlcolor=blue]{hyperref}

\newcommand{\trento}{T\raisebox{-.5ex}{R}ENTo\xspace}

\begin{document}

\title{\texorpdfstring{Jet quenching in oxygen-oxygen collisions at 5.36 TeV\\ with a Pb--Pb-calibrated JETSCAPE model}{Jet quenching in oxygen-oxygen collisions at 5.36 TeV with a Pb-Pb-calibrated JETSCAPE model}}

\author{Neelkamal Mallick}
\email[]{neelkamal.mallick@cern.ch}
\affiliation{Department of Physics, University of Jyv\"askyl\"a, P.O. Box 35, FI-40014, Jyv\"askyl\"a, Finland}

\author{Kyeongho Lee}
\email[]{leeguard@jbnu.ac.kr}
\affiliation{Division of Science Education, Jeonbuk National University, Jeonju 54896, Republic of Korea}

\author{D.~J.~Kim}
\email[Corresponding author: ]{dong.jo.kim@jyu.fi}
\affiliation{Department of Physics, University of Jyv\"askyl\"a, P.O. Box 35, FI-40014, Jyv\"askyl\"a, Finland}

\author{Suraj Prasad}
\email[]{suraj.prasad@cern.ch}
\affiliation{HUN-REN Wigner Research Centre for Physics,
29--33 Konkoly-Thege Mikl\'os Str., H-1121 Budapest, Hungary}

\author{Eun-Joo Kim}%
\email[]{ejkim@jbnu.ac.kr}
\affiliation{Division of Science Education, Jeonbuk National University, Jeonju 54896, Republic of Korea}

\date{December 28, 2026}

\begin{abstract}

Recent measurements of collective flow and high-$p_{\rm T}$ yield suppression in OO and Ne--Ne collisions have strengthened the case for a deconfined medium in light-ion systems at the LHC. These collisions offer a controlled setting in which to study the system-size dependence of parton energy loss. We present JETSCAPE calculations of the nuclear modification factor ($R_{\rm AA}$) for charged hadrons and charged jets, and of the per-trigger yield modification ($I_{\rm AA}$), in OO collisions at $\sqrt{s_{\rm NN}}=5.36$ TeV. The initial-state geometry is modeled using \trento\ with $\alpha$-cluster nuclear configurations of $^{16}$O described by PGCM calculations. The subsequent medium evolution is described by a boost-invariant viscous hydrodynamic model with MUSIC. For the description of parton energy loss, a multistage framework consisting of MATTER+LBT models is used, with parameters constrained by hadron and jet suppression measurements in Pb--Pb collisions at the LHC. Initial-state nuclear effects are incorporated through the EPPS16 nuclear parton distribution functions for $^{16}$O, while free-proton parton distributions are used for the pp reference. The nuclear PDF contribution is obtained by repeating the calculation without the nuclear modification. The $I_{\rm AA}$ results are compared with the PYTHIA 8 Angantyr baseline, which estimates the size of event-activity selection effects. The minimum-bias charged-hadron $R_{\rm AA}$ lies above the CMS measurement for $8<p_{\rm T}<30$ GeV/$c$.

\end{abstract}

\maketitle


\section{Introduction}
\label{sec:intro}

The observation of long-range azimuthal correlations and collective flow in high-multiplicity proton--proton (pp) and proton--nucleus (pA) collisions has challenged the traditional distinction between small and large collision systems, raising questions about the possible formation of quark--gluon plasma (QGP) droplets in the smallest hadronic collisions~\cite{Busza:2018rrf,Nagle:2018nvi}. In heavy-ion collisions, high-momentum partons produced in initial hard scatterings propagate through the QGP medium and undergo successive branchings, developing into parton showers. Through their interactions with the medium, partons lose energy via elastic scattering and medium-induced soft gluon radiation at large angles. This phenomenon, known as jet quenching~\cite{Bjorken:1982tu,Baier:1996sk}, provides a powerful probe of the microscopic properties of the QGP. In particular, modifications to the parton showers and the redistribution of their energy carry information about the medium's underlying structure and transport properties. Together with collective effects and jet quenching, heavy-ion collisions provide a comprehensive picture of the QGP dynamics. In contrast, the presence and extent of jet quenching in small collision systems remain an open question. Although measurements in pp and p--Pb collisions have reported hints of medium-like effects, unambiguous evidence for parton energy loss comparable to that observed in heavy-ion collisions has yet to be established~\cite{ALICE:2023plt,ALICE:2017svf,ATLAS:2022iyq}.

Recent measurements in OO and Ne--Ne collisions at \(\sqrt{s_{\rm NN}}=5.36\)~TeV from the ALICE and CMS collaborations provide evidence for collective dynamics in light-ion collisions~\cite{ALICE:2025flow,CMS:2025flow}. Of particular interest is whether the medium produced in these systems is sufficiently dense and long-lived to induce measurable energy loss of high-momentum partons. The CMS Collaboration reported significant suppression of inclusive charged-particle production in OO collisions over the transverse-momentum range \(3 < p_{\mathrm T} < 100\)~GeV/\(c\), with the nuclear modification factor reaching a minimum of \(R_{\mathrm{AA}}=0.69\pm0.04\) around \(p_{\mathrm T}=6\)~GeV/\(c\)~\cite{CMS:2025bta}. Complementary ALICE measurements of neutral-pion production in OO and pO collisions provide further evidence for final-state parton energy loss. In particular, the suppression observed in OO collisions cannot be explained solely by cold nuclear matter effects, as indicated by comparison with the pO system~\cite{ALICE:2026OO}. Moreover, CMS measurements of charged-particle suppression across OO, Ne--Ne, Xe--Xe, and Pb--Pb collisions reveal a systematic dependence on the size of the colliding nuclear system, with energy-loss models reproducing the observed trends at high transverse momentum~\cite{CMS:2026systems}.

Complementary constraints come from preliminary ALICE measurements of jet-like dihadron correlations: the per-trigger yield modification \(I_{\rm AA}\) indicates away-side suppression in OO collisions consistent with jet--medium interactions~\cite{Mallick:2026dti}, while the near-side peak at low \(p_{\rm T}\) in OO and Ne--Ne collisions broadens with increasing multiplicity and, in central collisions, approaches the width measured in Pb--Pb collisions, which may indicate a medium-induced modification of soft jet fragmentation~\cite{Prasad:2026xnp}. Further evidence comes from STAR measurements in OO collisions at $\sqrt{s_{\rm NN}}=200$~GeV, where both associated-hadron and recoil charged-particle jet yields exhibit approximately 20\% suppression in high- relative to low-event-activity collisions, providing evidence for final-state parton energy loss~\cite{STAR:2026nfy}. These results make light-ion collisions valuable for investigating the onset and system-size dependence of parton energy loss, and for testing the limits of jet-quenching phenomena in small systems producing QGP.

Several theoretical studies have explored the possibility of observing parton energy loss in light-ion collisions. Early predictions for OO collisions demonstrated the sensitivity of high-\(p_{\rm T}\) hadron production to partonic rescattering and highlighted the importance of accurately determining the nuclear parton distribution functions (nPDFs) of the colliding nuclei~\cite{Huss:2020dwe,Huss:2020whe}. Subsequent no-quenching calculations of inclusive jets and of jet- and hadron-triggered semi-inclusive observables showed that cold nuclear matter effects alone move both \(R_{\rm AA}\) and \(I_{\rm AA}\) away from unity, and that nPDF uncertainties are a significant obstacle to identifying energy loss in small systems~\cite{Gebhard:2024flv}. Predictions with different energy-loss models, namely a BDMPS-Z-based model, a path-length-dependent energy-loss prescription, and JEWEL, have been made for OO and Ne--Ne collisions and show that the expected suppression depends on both the energy-loss dynamics and the nuclear geometry~\cite{vanderSchee:2025hoe}. Further predictions for parton energy loss in OO collisions have been obtained with different energy-loss formalisms~\cite{Zakharov:2021uza,Ke:2022gkq,Faraday:2024gzx,Pablos:2025cli}, and recent calculations describe the measured system-size dependence of high-\(p_{\rm T}\) suppression~\cite{Xie:2026nfc}. In small systems, the selection of events in classes of event activity can by itself bias high-\(p_{\rm T}\) yields and two-particle correlations, even in the absence of jet quenching~\cite{Park:2025mbt}. The \(\alpha\)-cluster structure of \(^{16}\)O modifies the initial geometry of OO collisions relative to a Woods--Saxon distribution~\cite{Behera:2023nwj,Zhao:2024feh,Sharma:2025jhs} and may affect \(R_{\rm AA}\)~\cite{Behera:2023oxe}; we use \(\alpha\)-clustered configurations but do not study the dependence of the jet observables on this choice.

In this work, we investigate parton energy loss in OO collisions at \(\sqrt{s_{\rm NN}}=5.36\)~TeV within the JETSCAPE framework~\cite{Putschke:2019yrg} via the nuclear modification factors \(R_{\rm AA}\) of charged hadrons and charged jets, together with the modification of per-trigger associated yields \(I_{\rm AA}\). The initial-state geometry is modeled with \trento~\cite{Moreland:2014oya} using realistic \(^{16}\)O configurations that incorporate \(\alpha\)-cluster structure from ab initio PGCM calculations~\cite{Frosini:2021ddm,Zhang:2024vkh}, followed by boost-invariant viscous hydrodynamic evolution with MUSIC~\cite{Schenke:2010nt,Schenke:2010rr}. Parton energy loss is described with the multistage MATTER+LBT approach~\cite{Majumder:2013re,Cao:2017qpx,He:2015pra,Cao:2017hhk,JETSCAPE:2022jer}, with parameters constrained by a Bayesian analysis of inclusive hadron and jet suppression in Pb--Pb collisions at the LHC~\cite{Kim:2026rik}. This setup allows the same energy-loss parameters to be tested in a substantially smaller and shorter-lived medium. Relative to previous studies of parton energy loss in OO collisions, our work tests whether energy-loss parameters constrained by Pb--Pb measurements carry over to OO collisions, and compares the expected \(I_{\rm AA}\) suppression with the event-activity selection bias estimated with Angantyr. The calculation gives a joint description of inclusive nuclear modification factors \(R_{\rm AA}\) and dihadron correlations \(I_{\rm AA}\) within a common JETSCAPE framework. The same model setup is used for both \(R_{\rm AA}\) and \(I_{\rm AA}\). Hard scatterings in OO collisions are generated with the EPPS16 nuclear parton distributions of \(^{16}\)O~\cite{Eskola:2016oht}, which remain weakly constrained for oxygen, while the pp reference uses free-proton parton distributions. The \(I_{\rm AA}\) results are compared with PYTHIA~8 Angantyr~\cite{Bierlich:2018xfw,Bierlich:2022pfr}, which includes no final-state parton energy loss and estimates the size of event-activity selection effects~\cite{Park:2025mbt}. Section~\ref{sec:generators} describes the event generators. Section~\ref{sec:results} presents \(R_{\rm AA}\) as a function of transverse momentum and \(I_{\rm AA}\) as functions of centrality and associated-particle transverse momentum. Section~\ref{sec:summary} summarizes the results.

\section{Event generators}
\label{sec:generators}

\subsection{JETSCAPE framework}
\label{sec:jetscape}

The JETSCAPE framework setup for OO collisions at $\sqrt{s_{\rm NN}} = 5.36$~TeV (version 3.7.1) employs PYTHIA~8~\cite{Bierlich:2022pfr} for the hard scatterings, using $2\to2$ QCD processes with initial-state radiation and multiparton interactions. Final-state radiation in PYTHIA is switched off, since the final-state parton shower is generated by MATTER. The same event sample, with the same physics parameters, nuclear PDFs, and medium, is used for the $R_{\rm AA}$ and $I_{\rm AA}$ calculations. Events are generated in intervals of the parton transverse momentum $\hat{p}_{\rm T}$, with $\hat{p}_{\rm T}$ lower limits well below the measured $p_{\rm T}$, and combined with their PYTHIA cross sections as weights.
The nucleonic configurations of $^{16}$O, including its $\alpha$-cluster structure, are calculated with the Projected Generator Coordinate Method (PGCM)~\cite{Frosini:2021ddm,Zhang:2024vkh}. These configurations are used in \trento~\cite{Moreland:2014oya}, which generates the initial energy-density profile of OO collisions. The \trento\ configuration uses the following parameters: normalization parameter $N = 22.9$, reduced thickness parameter $p = -0.079$, fluctuation parameter $k = 0.511$, nucleon width $\sigma = 0.578$~fm, minimum nucleon distance $d_{\rm min} = 0.997$~fm, and inelastic nucleon--nucleon cross section $\sigma_{\rm NN} = 68$~mb.

\begin{figure}[!ht]
\centering
\includegraphics[width=0.95\linewidth]{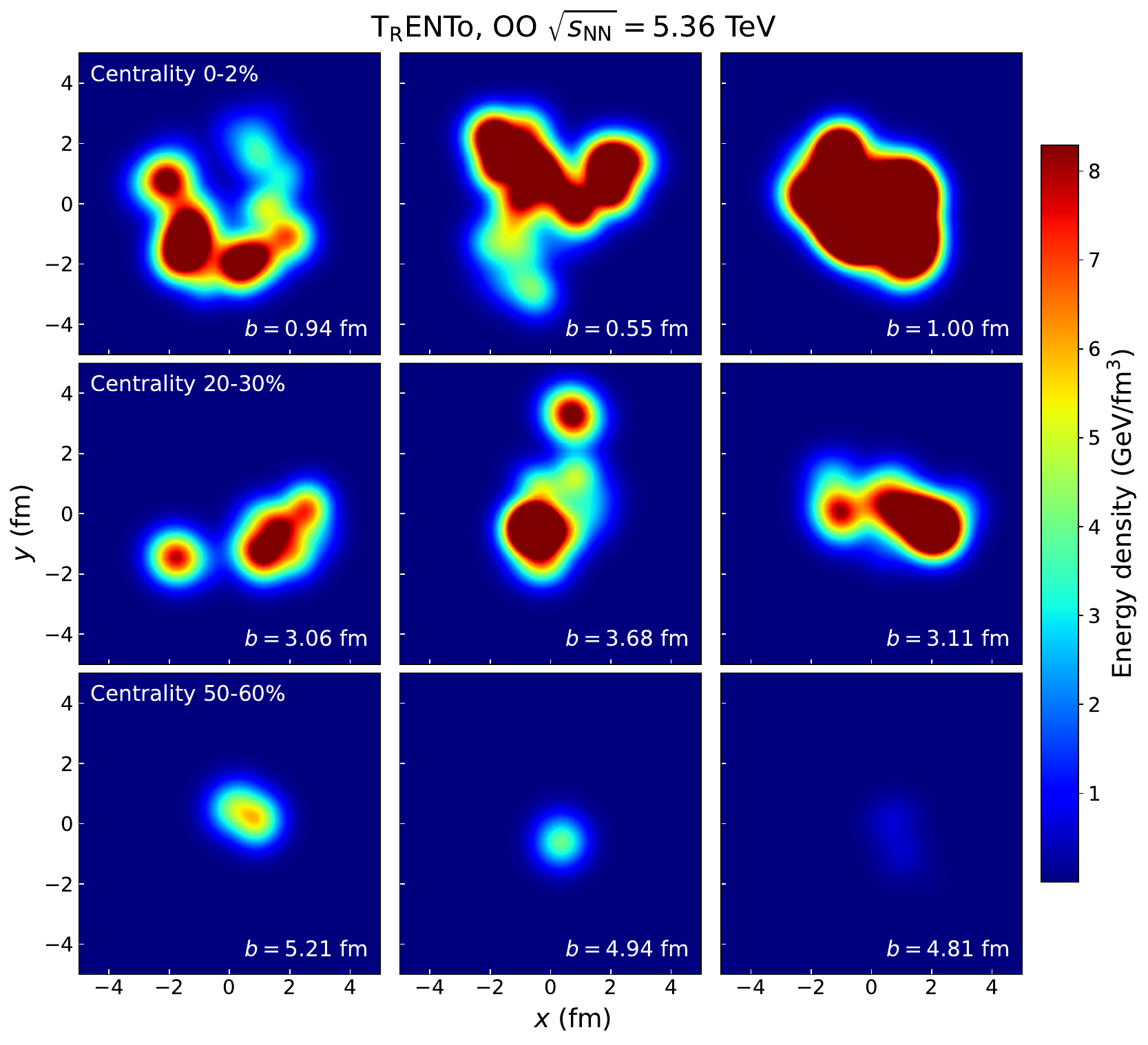}
\caption{
    Energy density profiles for OO collisions at $\sqrt{s_{\rm NN}} = 5.36$~TeV obtained from \trento. Rows show the centrality classes 0--2$\%$, 20--30\% and 50--60$\%$, defined by the impact parameter, and columns show three randomly sampled events in each class. The energy density is shown as a function of the transverse coordinates $x$ and $y$.}
\label{fig:energy_density_profiles}
\end{figure}

Figure~\ref{fig:energy_density_profiles} shows the energy density profiles for OO collisions at $\sqrt{s_{\rm NN}} = 5.36$~TeV obtained from \trento. Within a given centrality class, the energy density varies strongly from event to event because of the $\alpha$-cluster structure of $^{16}$O and the event-by-event fluctuations of the nucleon positions. A sample of 100 events is used for each centrality class so that the initial conditions are represented when the calculated observables are compared with experimental data.

The evolution of each \trento\ energy-density profile is then performed with the MUSIC (MUScl for Ion Collisions) viscous hydrodynamic model~\cite{Schenke:2010nt} in boost-invariant (2+1)-dimensional mode. No pre-equilibrium dynamics is applied: the \trento\ profile initializes the hydrodynamic evolution directly at the proper time $\tau_0 = 0.5$~fm/$c$. The equation of state is the lattice-QCD equation of state of the HotQCD Collaboration~\cite{HotQCD:2014kol}, matched to a hadron resonance gas. The temperature-dependent shear viscosity $\eta/s$ and bulk viscosity $\zeta/s$ follow the parameterizations of Ref.~\cite{Parkkila:2021yha}. The shear viscosity follows a parameterized temperature dependence with a minimum value $(\eta/s)_{\rm min} = 0.093$, while the bulk viscosity peaks at $T = 0.1889$~GeV with a maximum value $(\zeta/s)_{\rm max} = 0.045$. The hydrodynamic evolution ends at the freezeout temperature $T_{\rm fo} = 0.1595$~GeV.

Jet energy loss is modeled with the multistage MATTER+LBT approach~\cite{JETSCAPE:2022jer}, in which each parton is handled by one of two models depending on its virtuality. While the virtuality is above the switching scale $Q_0$, the parton is evolved by the MATTER (Modular All Twist Transverse-scattering Elastic-drag and Radiation) model~\cite{Majumder:2013re,Cao:2017qpx}, which describes the high-virtuality parton shower and includes medium recoil effects. Below $Q_0$, it is evolved by the LBT (Linear Boltzmann Transport) model~\cite{He:2015pra,Cao:2017hhk}, which treats the low-virtuality regime with a running strong coupling. The energy-loss modules use a time step $\Delta t = 0.1$~fm/$c$ and a start time $t_{\rm start}$ given below.

\begin{figure*}[!ht]
    \centering
    \includegraphics[width=0.4\textwidth]{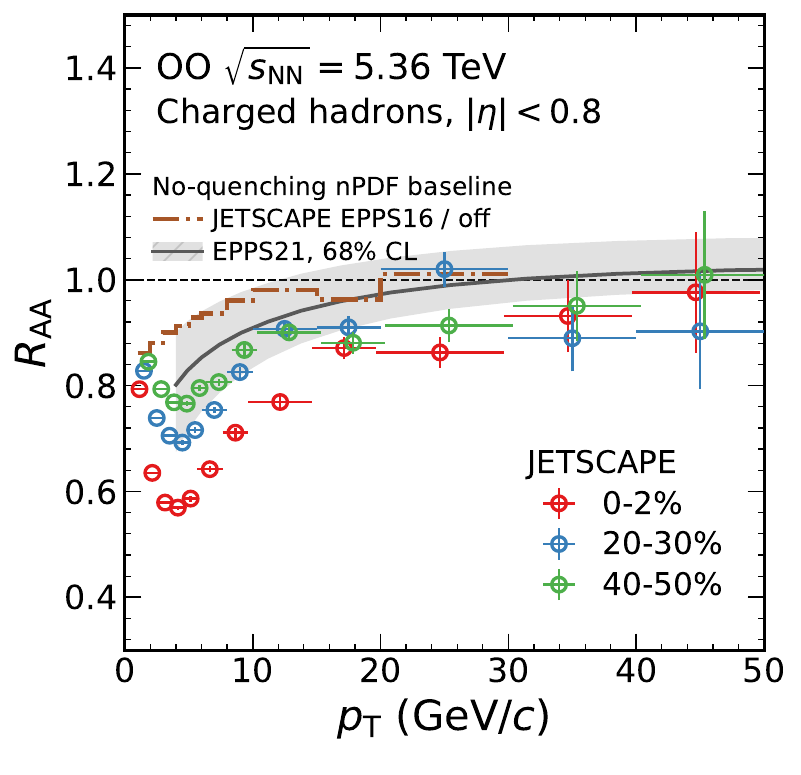}
    \includegraphics[width=0.4\textwidth]{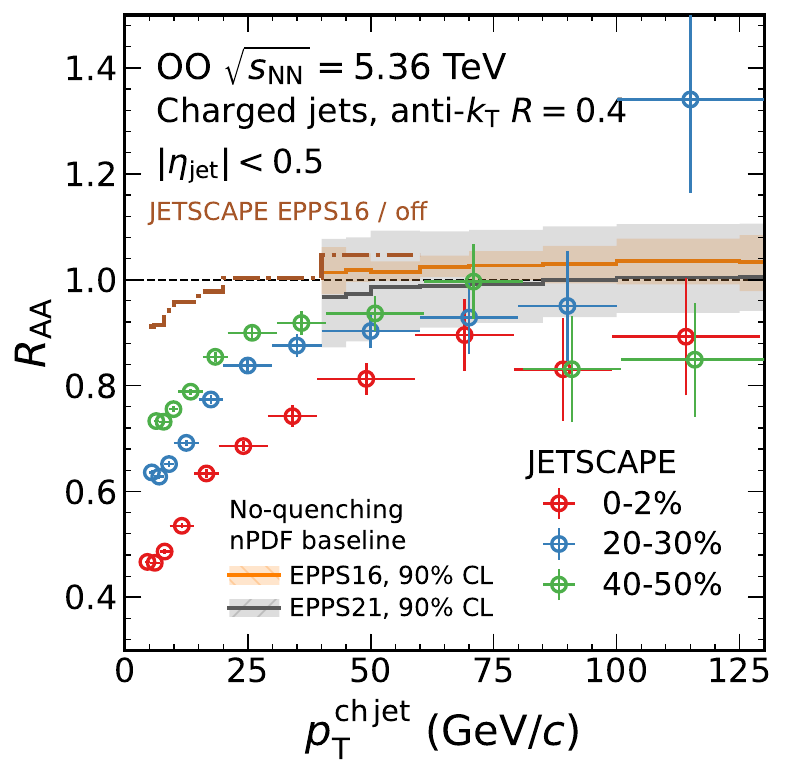}
    \caption{Nuclear modification factor, $R_{\rm AA}$, for charged particles (left panel) and charged jets (right panel) in OO collisions at $\sqrt{s_{\rm NN}}=5.36$~TeV in the 0--2\%, 20--30\%, and 40--50\% centrality classes from JETSCAPE simulations. Vertical bars show statistical uncertainties and horizontal bars the $p_{\rm T}$ interval widths. Bands show no-quenching nPDF baselines: EPPS21 at NLO with 68\% CL nPDF uncertainties for charged hadrons~\cite{Mazeliauskas:2025clt}, and EPPS16 and EPPS21 with 90\% CL for inclusive full jets ($|y_{\rm jet}|<3$) at $\sqrt{s_{\rm NN}}=6.8$~TeV~\cite{Gebhard:2024flv}. The dash-dotted line shows the ratio of the minimum-bias JETSCAPE $R_{\rm AA}$ with EPPS16 to that without nuclear modification of the PDFs.}
    \label{fig:raa_figures}
\end{figure*}

\begin{figure*}[!ht]
    \centering
    \includegraphics[width=0.45\textwidth]{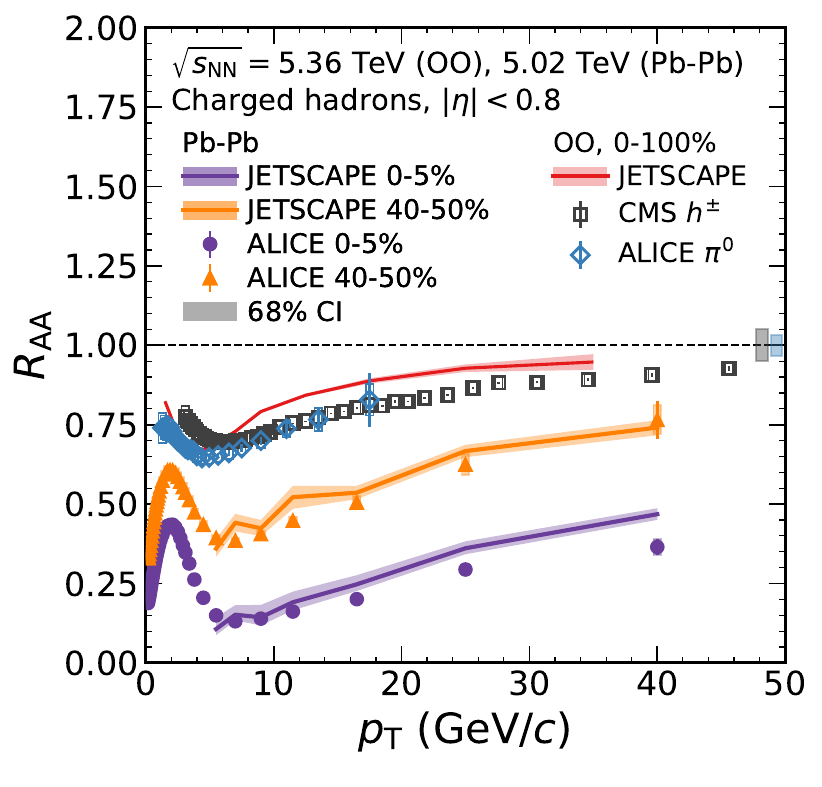}
    \includegraphics[width=0.45\textwidth]{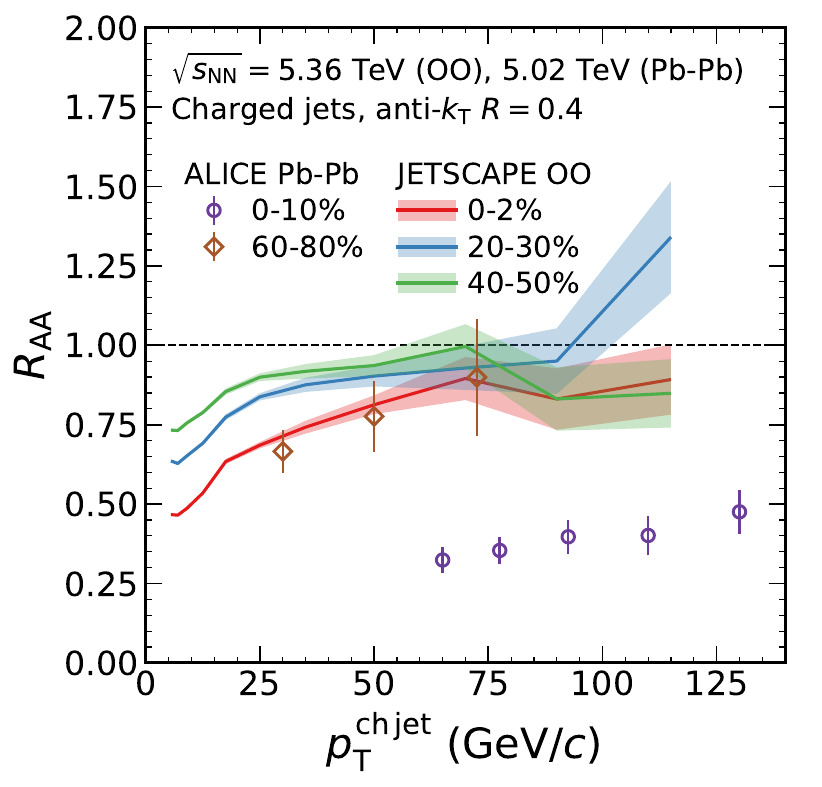}
    \caption{JETSCAPE $R_{\rm AA}$ in OO collisions at $\sqrt{s_{\rm NN}}=5.36$~TeV compared with Pb--Pb collisions at $\sqrt{s_{\rm NN}}=5.02$~TeV. All OO calculations use the maximum a posteriori (MAP) parameters of Ref.~\cite{Kim:2026rik}, and their bands show statistical uncertainties only. Left: charged hadrons in minimum-bias OO collisions (shown up to $p_{\rm T}=40$~GeV/$c$ owing to limited statistics) compared with CMS~\cite{CMS:2025bta} and ALICE ($\pi^{0}$)~\cite{ALICE:2026OO} data. The Pb--Pb calculations for 0--5\% and 40--50\% collisions, compared with ALICE data~\cite{ALICE:2018vuu}, are emulator predictions from the posterior distribution of Ref.~\cite{Kim:2026rik}: lines show the posterior median and bands the 68\% credible interval. Right: charged jets with $R=0.4$ in 0--2\%, 20--30\%, and 40--50\% OO collisions compared with ALICE data for 0--10\% and 60--80\% Pb--Pb collisions~\cite{ALICE:2023waz}. Bars and boxes on the data show statistical and systematic uncertainties, respectively (total uncertainties for the Pb--Pb jets).}
    \label{fig:raa_pbpb}
\end{figure*}

Using Bayesian parameter estimation, the multistage MATTER+LBT energy-loss model was first calibrated to inclusive hadron suppression in Au--Au collisions at RHIC and Pb--Pb collisions at the LHC~\cite{JETSCAPE:2021ehl}. The parameters used in this study are taken from the Bayesian analysis of Ref.~\cite{Kim:2026rik}, which calibrated a six-parameter version of the model to charged-hadron and inclusive-jet suppression in Pb--Pb collisions at $\sqrt{s_{\rm NN}}=2.76$ and $5.02$~TeV measured by ALICE, ATLAS, and CMS. The maximum a posteriori values of that analysis are used for both the $R_{\rm AA}$ and $I_{\rm AA}$ calculations.
The jet-energy-loss parameterization is described below.

For the MATTER model, the temperature scale is $T_0 = 0.1595$~GeV and the virtuality factor is $\nu_{\rm vir} = 0.25$, with recoil effects enabled. The $\hat{q}$ parameterization (type 6)~\cite{Kim:2026rik} follows the form
\begin{equation}
\hat{q}(E, T, Q) = \hat{q}_{\rm HTL}^{\rm run} f(Q^2),
\label{eq:qhat_type6}
\end{equation}
where
\begin{equation}
\hat{q}_{\rm HTL}^{\rm run} = C_A \frac{50.4864}{\pi} \alpha_s^{\rm run}(\mu^2) \alpha_s^{\rm fix} T^3 \log\left(\frac{\mu^2}{\alpha_s^{\rm fix} 6\pi T^2}\right),
\label{eq:qhat_htl}
\end{equation}
and
\begin{widetext}
\begin{equation}
f(Q^2) = \frac{\exp(C(1-x_B))-1}{1+A\ln(Q^2/0.04)+B\ln^2(Q^2/0.04)} \cdot \frac{1+A\ln(Q_0^2/0.04)+B\ln^2(Q_0^2/0.04)}{\exp(C(1-x_{B0}))-1}\Big|_{Q> Q_0},
\label{eq:qhat_f}
\end{equation}
\end{widetext}
where $E$ is the parton energy, $T$ is the local medium temperature, $Q$ is the parton virtuality, $C_A$ is the color factor, $\alpha_s^{\rm run}(\mu^2)$ is the running strong coupling evaluated at the scale $\mu^2 = 2ET$, $\alpha_s^{\rm fix}$ is the fixed strong coupling parameter, and $x_B = Q^2/2E$ and $x_{B0} = Q_0^2/2E$, with $Q^2$ and $Q_0^2$ in GeV$^2$. For $Q \leq Q_0$, $f(Q^2) = 1$. The parameterization has six parameters: $\alpha_s^{\rm fix}$, $A$, $B$, $C$, $Q_0$ (switching virtuality), and $t_{\rm start}$ (start time). The calculations use $\alpha_s^{\rm fix} = 0.342$, $A = 10.638$, $B = 140.353$, $C = 0.282$, $Q_0 = 1.314$~GeV, and $t_{\rm start} = 0.104$~fm/$c$.

The LBT model uses the same $Q_0$ and $\alpha_s^{\rm fix}$ as MATTER, with running coupling enabled, and evolves all partons rather than only the leading one. Both models interact with the hydrodynamic medium where the local temperature exceeds $T_c = 0.1595$~GeV.

After the partons leave the QGP, the shower partons and the medium recoil partons are hadronized with the colorless hadronization module of JETSCAPE. In this scheme, the partons of each event are connected into color-singlet strings, with color connections assigned independently of the shower history, and fragmented with the Lund string model of PYTHIA~8. The negative (hole) partons left behind by the recoil treatment are hadronized separately. The resulting hole hadrons are not used for the charged-hadron $R_{\rm AA}$ and $I_{\rm AA}$, and their momentum is subtracted from the jets as described in Sec.~\ref{sec:results}. The bulk medium is not particlized (no Cooper--Frye sampling), and no hadronic afterburner is applied. The hydrodynamic medium therefore enters only through the temperature and flow-velocity fields used by the energy-loss modules, and the final state contains no bulk hadrons and no anisotropic flow.

\subsection{PYTHIA~8 Angantyr}
\label{sec:angantyr}

The Angantyr model~\cite{Bierlich:2018xfw}, implemented in PYTHIA~8~\cite{Bierlich:2022pfr}, describes nucleus--nucleus collisions as a superposition of nucleon--nucleon sub-collisions, with the number of sub-collisions determined by a Glauber--Gribov approach. Since no thermalized medium is formed, the model includes neither collective flow nor parton energy loss, and free-proton parton distributions are used. It does, however, retain the correlation between the event activity and hard processes, which makes it useful for estimating the size of selection-bias effects in OO collisions when classes are defined by the forward event activity~\cite{Park:2025mbt}. In particular, such correlations can modify per-trigger associated yields even in the absence of final-state parton energy loss, making Angantyr a useful baseline for interpreting \(I_{\rm AA}\). We therefore use PYTHIA~8 Angantyr only for the \(I_{\rm AA}\) analysis and not for \(R_{\rm AA}\). The latter is sensitive to deviations from binary-collision scaling arising from the underlying nucleon--nucleon superposition and energy-sharing mechanisms in Angantyr, which complicate its interpretation as a baseline for isolating partonic energy loss. Moreover, previous studies have demonstrated that additional hadronic rescattering effects can modify both high-\(p_{\rm T}\) spectra and away-side correlations even in the absence of a partonic energy-loss mechanism~\cite{daSilva:2020cyn}. 

We use PYTHIA~8.313 with the default (Monash~2013) parameters~\cite{Skands:2014pea} and generate around 165 million minimum-bias OO collisions at \(\sqrt{s_{\rm NN}}=5.36\)~TeV. Centrality classes are defined as percentiles of the charged-particle multiplicity in the ALICE FT0M acceptance, which is the sum of the amplitudes measured with the FT0A (\(3.5 < \eta < 4.9\)) and FT0C (\(-3.3 < \eta < -2.1\)) detectors~\cite{ALICE:2023udb}. The pp reference consists of 400 million inelastic pp collisions at \(\sqrt{s}=5.36\)~TeV generated with the same version and parameters. 

\begin{figure*}[!ht]
\centering
\includegraphics[width=0.45\textwidth]{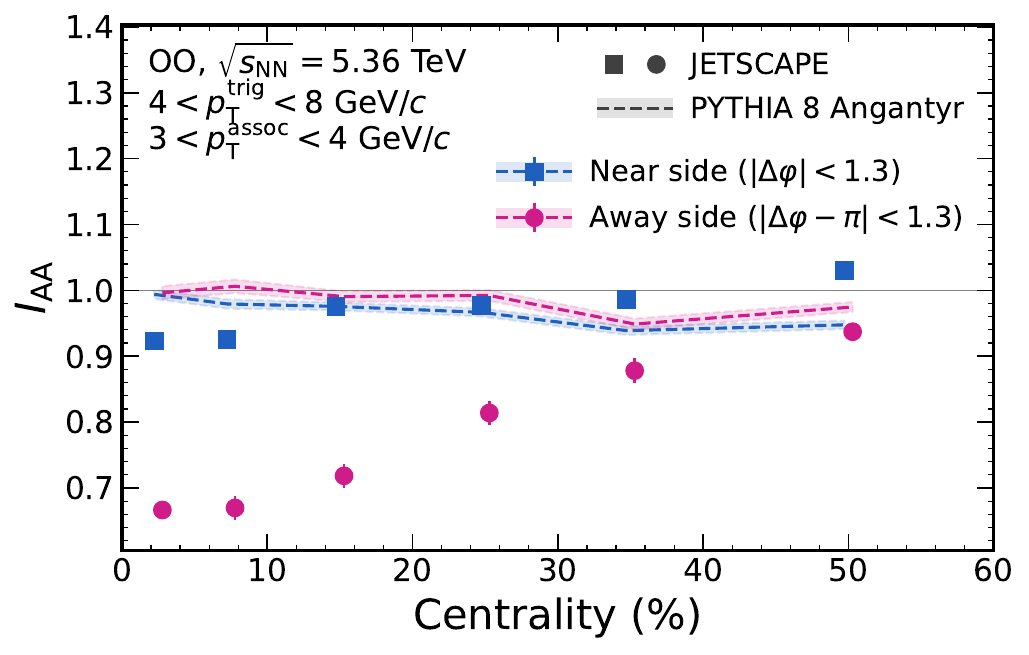}
\includegraphics[width=0.45\textwidth]{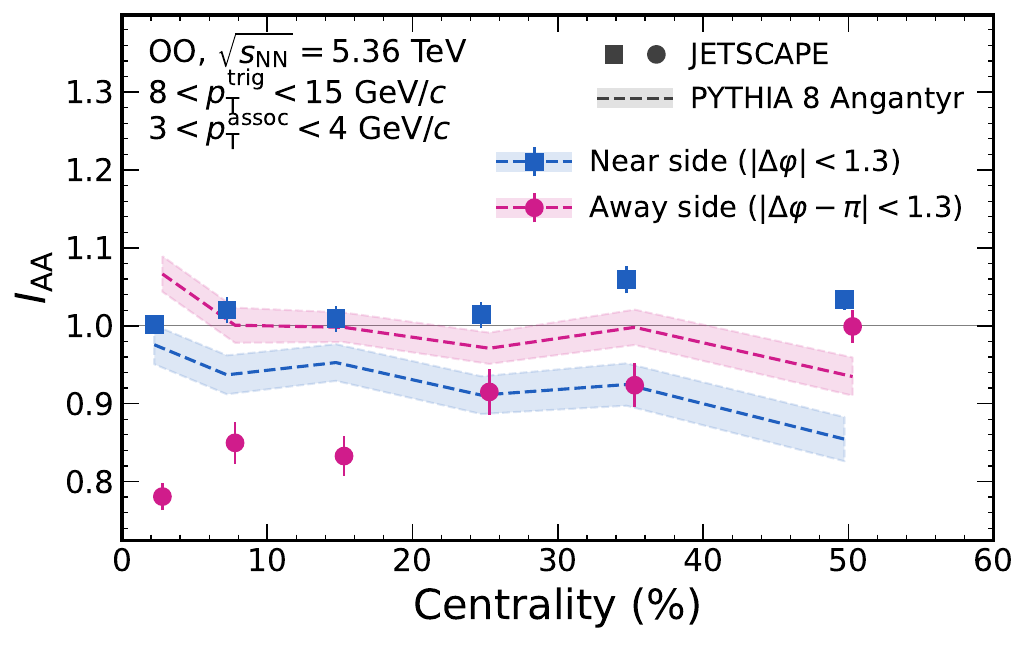}
\caption{Centrality dependence of $I_{\rm AA}$ from JETSCAPE (markers) and PYTHIA~8 Angantyr (dashed lines) for the near-side ($|\Delta\varphi|<1.3$) and away-side
($|\Delta\varphi-\pi|<1.3$) per-trigger yields for $3<p_{\rm T}^{\rm assoc}<4$~GeV/$c$ in OO
collisions at $\sqrt{s_{\rm NN}}=5.36$~TeV for $4<p_{\rm T}^{\rm trig}<8$~GeV/$c$ and $8<p_{\rm T}^{\rm trig}<15$~GeV/$c$. Bars on the JETSCAPE markers and bands on the Angantyr lines show statistical uncertainties.}
\label{fig:IAA_cent}
\end{figure*}

\section{Results and discussion}
\label{sec:results}

The nuclear modification factor, $R_{\rm AA}$, is the ratio of the charged-particle yield in nucleus--nucleus (AA) collisions to that in pp collisions, scaled by the number of binary nucleon--nucleon collisions $\langle N_{\rm coll}\rangle$. In the JETSCAPE calculation each OO event contains a single hard nucleon--nucleon scattering embedded in the medium, so no $\langle N_{\rm coll}\rangle$ scaling is needed and $R_{\rm AA}$ is the ratio of the cross-section-weighted spectra,
\begin{equation}
R_{\rm AA}(p_{\rm T})
= \frac{\mathrm{d}\sigma_{\rm OO}/\mathrm{d}p_{\rm T}}{\mathrm{d}\sigma_{\rm pp}/\mathrm{d}p_{\rm T}}\,,
\label{eq:RAA}
\end{equation}
where $\mathrm{d}\sigma_{\rm OO}/\mathrm{d}p_{\rm T}$ is the spectrum of one hard scattering in the OO medium, weighted with the PYTHIA cross sections, and $\mathrm{d}\sigma_{\rm pp}/\mathrm{d}p_{\rm T}$ is the corresponding pp spectrum.
Charged hadrons are selected at $|\eta|<0.8$. Charged jets are reconstructed with the anti-$k_{\rm T}$ algorithm with $R=0.4$ from charged particles with $p_{\rm T}>0.15$~GeV/$c$ and $|\eta|<0.5$, and jets with $|\eta_{\rm jet}|<0.5$ are kept. The momentum of the hole hadrons within $\Delta R<0.4$ of the jet axis is subtracted from the jet momentum.
In this definition, pp collisions are the ``no-QGP'' baseline, and
$R_{\rm AA}=1$ corresponds to an incoherent superposition of nucleon--nucleon collisions. Inclusive charged hadrons and inclusive and semi-inclusive charged jets are strongly suppressed, \textit{i.e.}, $R_{\rm AA}\ll 1$, in central Au--Au collisions at RHIC and in central Pb--Pb collisions at the LHC~\cite{PHENIX:2001hpc,PHENIX:2003djd,STAR:2003fka,ALICE:2010yje,CMS:2012aa,ALICE:2018vuu,CMS:2016xef, STAR:2017hhs,STAR:2020xiv,ALICE:2013dpt,ALICE:2015mdb,ALICE:2023waz}. However, the nuclear modification factors in minimum-bias d--Au and p--Pb collisions remain consistent with unity ($R_{\rm d-Au},~R_{\rm p-Pb}\approx1$) up to a modest Cronin enhancement at intermediate $p_{\rm T}$ ~\cite{PHENIX:2003qdw,STAR:2003pjh,ALICE:2012mj}. This affirms that initial-state effects including nuclear parton distributions, $k_{\rm T}$ broadening, and cold-nuclear-matter energy loss are insufficient to cause the observed suppression in heavy-ion collisions. Calculations of medium-induced gluon radiation and elastic scattering in the QGP, based on the BDMPS-Z, GLV, higher-twist and AMY formalisms and implemented in Monte Carlo models such as MARTINI, JEWEL, the hybrid model and CUJET, reproduce the measured $R_{\rm AA}$ at RHIC and the LHC~\cite{Baier:1996sk,Gyulassy:2000er,Wang:2001ifa,Arnold:2002ja,Salgado:2003gb,Schenke:2009gb,Zapp:2012ak,Casalderrey-Solana:2014bpa,Xu:2015bbz,JET:2013cls}. Thus, $R_{\rm AA}\ll 1$ in central heavy-ion collisions is attributed to parton energy loss in the QGP.

\begin{figure*}[!ht]
\centering
\includegraphics[width=0.45\textwidth]{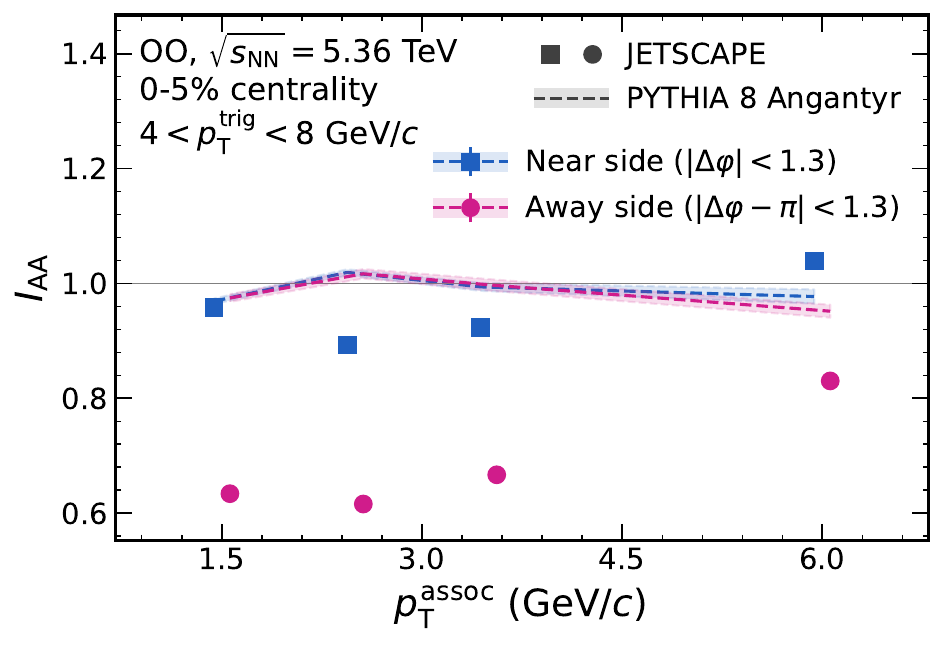}
\includegraphics[width=0.45\textwidth]{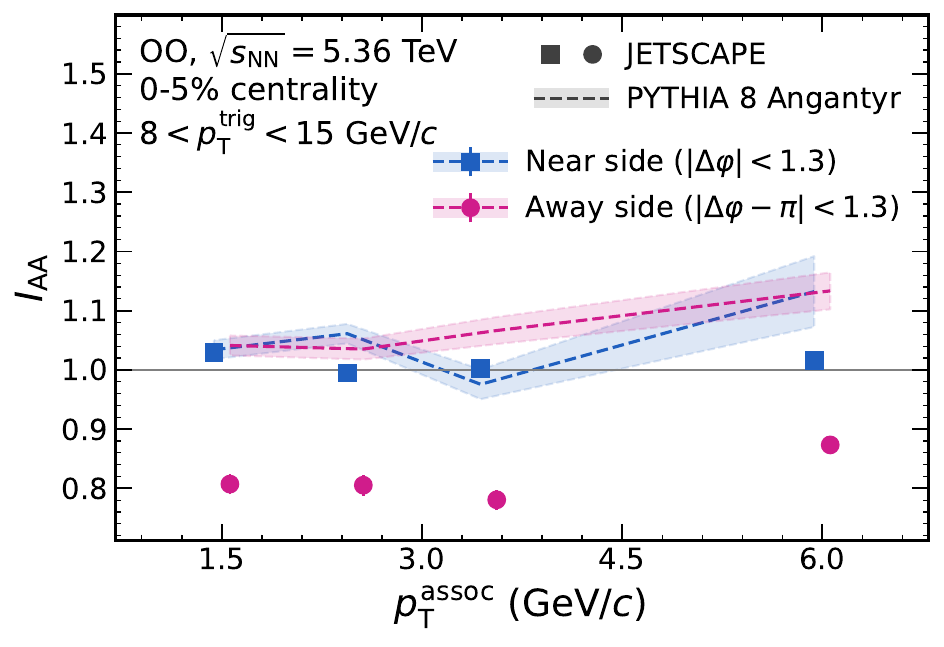}
\caption{Associated-transverse-momentum dependence of $I_{\rm AA}$ from JETSCAPE (markers) and PYTHIA~8 Angantyr (dashed lines) for the near-side ($|\Delta\varphi|<1.3$) and away-side
($|\Delta\varphi-\pi|<1.3$) per-trigger yields in the 0--5\% centrality class of OO
collisions at $\sqrt{s_{\rm NN}}=5.36$~TeV for $4<p_{\rm T}^{\rm trig}<8$~GeV/$c$ and $8<p_{\rm T}^{\rm trig}<15$~GeV/$c$. Bars on the JETSCAPE markers and bands on the Angantyr lines show statistical uncertainties.}
\label{fig:IAA_assoc}
\end{figure*}

Figure~\ref{fig:raa_figures} shows $R_{\rm AA}$ for charged hadrons (left panel) and charged jets (right panel) in OO collisions at $\sqrt{s_{\rm NN}}=5.36$~TeV for the 0--2\%, 20--30\%, and 40--50\% centrality classes from the JETSCAPE simulation. Centrality classes in the calculation are defined by the impact parameter in \trento. When the same events are instead grouped into centrality classes defined by the \trento\ entropy, the charged-hadron $R_{\rm AA}$ changes by about 2\% in most classes and decreases by up to 5--8\% at $5<p_{\rm T}<15$~GeV/$c$ in the 0--2\% class, while the charged-jet $R_{\rm AA}$ changes by 2--5\% in most classes and decreases by up to 7--10\% at $8<p_{\rm T}^{\rm ch\,jet}<20$~GeV/$c$ in the 0--2\% class. For both observables, $R_{\rm AA}$ is below unity over most of the $p_{\rm T}$ range and shows a clear centrality hierarchy, with stronger suppression in more central collisions. The charged-hadron $R_{\rm AA}$ in the 0--2\% class reaches a minimum of about 0.57 at $4<p_{\rm T}<5$~GeV/$c$ and rises to 0.86--0.98 above 15~GeV/$c$. At the minimum, $R_{\rm AA}$ is about 0.69 in the 20--30\% class and 0.77 in the 40--50\% class. The charged-jet $R_{\rm AA}$ in the 0--2\% class is about 0.47 at $5<p_{\rm T}^{\rm ch\,jet}<8$~GeV/$c$ and rises to about 0.8--0.9 for $40<p_{\rm T}^{\rm ch\,jet}<80$~GeV/$c$, while in the same lowest interval it is about 0.63 in the 20--30\% class and 0.73 in the 40--50\% class. The centrality classes are not separated within the statistical uncertainties above about 30~GeV/$c$ for charged hadrons and 60~GeV/$c$ for charged jets, where the highest charged-jet value, $1.34\pm0.18$ in the 20--30\% class, is within two standard deviations of unity.

Figure~\ref{fig:raa_pbpb} compares OO and Pb--Pb collisions for both calculations and data. The Pb--Pb charged-hadron $R_{\rm AA}$ is obtained with the same MATTER+LBT model from the posterior distribution of Ref.~\cite{Kim:2026rik}, using a Gaussian-process emulator trained down to $p_{\rm T}=5$~GeV/$c$ below the calibrated range of $p_{\rm T}>10$~GeV/$c$. For $5<p_{\rm T}<10$~GeV/$c$, this calculation agrees with the ALICE Pb--Pb data~\cite{ALICE:2018vuu}. For minimum-bias OO collisions, the yield per OO collision is first obtained by summing the class yields weighted by the class width and the mean number of binary collisions $\langle N_{\rm coll}\rangle$ of the class, since the hard-scattering rate in each class scales with $N_{\rm coll}$, and $R_{\rm AA}$ is then calculated with the minimum-bias $\langle N_{\rm coll}\rangle$. The resulting JETSCAPE $R_{\rm AA}$ is 0.69--0.73 for $5<p_{\rm T}<8$~GeV/$c$, compared with $0.70\pm0.04$ for CMS~\cite{CMS:2025bta} and 0.65--0.67 for ALICE $\pi^{0}$~\cite{ALICE:2026OO}, but it rises faster with $p_{\rm T}$ than the data and lies above the CMS data by 0.08--0.09 for $8<p_{\rm T}<30$~GeV/$c$ (0.79--0.93, compared with 0.72--0.84 for CMS and 0.70--0.83 for ALICE up to 20~GeV/$c$). The calculation is for charged hadrons at $|\eta|<0.8$, while CMS measures charged particles at $|\eta|<1$ and ALICE neutral pions at $|y|<0.8$, both with $1/A^{2}$ scaling of the cross-section ratio, which is equivalent to the $\langle N_{\rm coll}\rangle$ weighting used here for minimum-bias collisions. In 0--2\% OO collisions, $R_{\rm AA}$ (0.59--0.71, Fig.~\ref{fig:raa_figures}) is close to that measured in 60--70\% Pb--Pb collisions (0.58--0.62)~\cite{ALICE:2018vuu}. For charged jets, $R_{\rm AA}$ in 0--2\% OO collisions agrees with that in 60--80\% Pb--Pb collisions for $30<p_{\rm T}^{\rm ch\,jet}<75$~GeV/$c$, whereas in 0--10\% Pb--Pb collisions it is 0.32--0.48 for $60<p_{\rm T}^{\rm ch\,jet}<140$~GeV/$c$~\cite{ALICE:2023waz}.

The weaker suppression in OO than in central Pb--Pb collisions is consistent with shorter in-medium path lengths and a shorter-lived medium. JETSCAPE predicts this trend without retuning the MATTER+LBT energy-loss parameters. The OO calculation uses EPPS16 nuclear parton distributions for the hard scattering~\cite{Eskola:2016oht}, so the predicted $R_{\rm AA}$ includes both initial-state nuclear PDF effects and final-state parton energy loss. To quantify the nuclear PDF contribution, the OO events were regenerated with the nuclear modification switched off and all other settings unchanged. The ratio of $R_{\rm AA}$ with EPPS16 to that without nuclear modification is independent of centrality: for charged hadrons it is about 0.86 at $1<p_{\rm T}<2$~GeV/$c$ and 0.91 at $4<p_{\rm T}<5$~GeV/$c$, and approaches unity within a few percent above 10~GeV/$c$; for charged jets it rises from about 0.91 at $5<p_{\rm T}^{\rm ch\,jet}<8$~GeV/$c$ to unity above 20~GeV/$c$. This low-$p_{\rm T}$ reduction arises from gluon shadowing at small $x$ and is consistent with the no-quenching nPDF baselines shown in Fig.~\ref{fig:raa_figures}~\cite{Mazeliauskas:2025clt,Gebhard:2024flv}. Only the central EPPS16 set is used, so nPDF uncertainties are not propagated to the predictions. Since the nuclear PDFs of oxygen remain poorly constrained, comparisons with pO data can help constrain the cold-nuclear-matter contribution to $R_{\rm AA}$ in OO collisions in the future~\cite{Mazeliauskas:2025clt,ALICE:2026OO}.

The per-trigger yield modification $I_{\rm AA}$ is the ratio of the
associated yield per trigger particle in OO collisions to that in pp
collisions,
\begin{equation}
I_{\rm AA}
= \frac{Y_{\rm AA}^{\rm near/away}}{Y_{\rm pp}^{\rm near/away}}\,,
\label{eq:IAA}
\end{equation}
where $Y$ denotes the near- or away-side associated yield per trigger particle~\cite{Mallick:2026dti}. ALICE has reported preliminary near- and away-side $I_{\rm AA}$ measurements in OO collisions at $\sqrt{s_{\rm NN}}=5.36$~TeV~\cite{Mallick:2026dti}, extending earlier measurements in Pb--Pb collisions~\cite{ALICE:2011gpa}. The pp reference is generated with JETSCAPE using PYTHIA hard scatterings with the same $\hat{p}_{\rm T}$ lower limits as in OO collisions, free-proton PDFs, vacuum MATTER showers with $Q_0=1.0$~GeV and no recoil, and the same colorless hadronization as in OO. Charged particles at midrapidity, $|\eta|<0.8$, with $p_{\rm T}>1$~GeV/$c$ are used to construct two-particle correlations in $\Delta\eta$ and $\Delta\varphi$. The correlations are corrected for pair acceptance with mixed events and projected onto $\Delta\varphi$ over $|\Delta\eta|<1.3$~\cite{Mallick:2026dti}. The near- and away-side yields are integrated over $|\Delta\varphi|<1.3$ and $|\Delta\varphi-\pi|<1.3$, respectively. For both yields, the calculation subtracts a flat pedestal obtained with the zero-yield-at-minimum (ZYAM) method. The preliminary ALICE results subtract additional azimuthal flow modulation ($v_2$,~$v_3$) from the yields~\cite{Mallick:2026dti}. As described in Sec.~\ref{sec:jetscape}, the final state of this JETSCAPE simulation contains no bulk hadrons and therefore no anisotropic flow, so no such subtraction is performed here. The simulation defines centrality by impact parameter, while ALICE uses forward event activity, so comparisons of the centrality dependence are only qualitative.

The consistency of the OO setup with this pp reference was checked with two additional samples generated without nuclear PDFs. In the first, the OO configuration (MATTER+LBT with recoil and $Q_0=1.314$~GeV) is run with the hydrodynamic medium replaced by a static medium at $T=0.05$~GeV, below $T_c$, so that the partons pass through the full medium chain without being modified. This sample reproduces the pp reference within 2\% for the charged-hadron spectrum at $1<p_{\rm T}<15$~GeV/$c$ and the charged-jet spectrum at $5<p_{\rm T}^{\rm ch\,jet}<40$~GeV/$c$, and within 6\% for the near- and away-side per-trigger yields. In the second, the vacuum pp configuration is run with $Q_0=1.314$~GeV instead of 1.0~GeV. The change in $Q_0$ alone raises the charged-hadron yield by 1--3\% and the charged-jet yield by 4\% at $5<p_{\rm T}^{\rm ch\,jet}<10$~GeV/$c$, and changes the per-trigger yields by less than 2.5\%. The remaining differences between the OO and pp settings lower the charged-hadron and charged-jet yields by 2--6\%, so the two effects partly cancel. The pp reference with $Q_0=1.0$~GeV is therefore used for both $R_{\rm AA}$ and $I_{\rm AA}$.

Figure~\ref{fig:IAA_cent} shows $I_{\rm AA}$ as a function of centrality in OO collisions from the JETSCAPE simulation at fixed $3<p_{\rm T}^{\rm assoc}<4$~GeV/$c$. The left panel shows the trigger interval $4<p_{\rm T}^{\rm trig}<8$~GeV/$c$ and the right panel shows $8<p_{\rm T}^{\rm trig}<15$~GeV/$c$. For $4<p_{\rm T}^{\rm trig}<8$~GeV/$c$, the away-side $I_{\rm AA}$ decreases from 0.94 in the 40--60\% class to 0.67 in the 0--5\% class, and the near-side $I_{\rm AA}$ decreases from 1.03 to 0.92. For $8<p_{\rm T}^{\rm trig}<15$~GeV/$c$ the away-side $I_{\rm AA}$ decreases from 1.00 to 0.78, while the near-side $I_{\rm AA}$ stays within 6\% of unity. This centrality dependence of the away-side $I_{\rm AA}$ follows the pattern established in Pb--Pb collisions~\cite{ALICE:2011gpa}. In both systems the away-side yield is more suppressed than the near-side yield for a given centrality class, and the suppression strengthens toward central collisions. This asymmetry between near- and away-side yields is expected from jet quenching: the recoiling parton that produces the away-side associated hadrons typically traverses a longer path through the medium, whereas the trigger requirement favors near-side partons produced closer to the surface and directed outward. The away-side suppression weakens when the trigger interval is raised from $4<p_{\rm T}^{\rm trig}<8$~GeV/$c$ to $8<p_{\rm T}^{\rm trig}<15$~GeV/$c$. This can have two contributions. First, partons with lower momenta lose a larger fraction of their energy in the medium~\cite{Majumder:2010qh,Cunqueiro:2021wls}. Second, for a given $p_{\rm T}^{\rm assoc}$, a lower $p_{\rm T}^{\rm trig}$ probes a higher momentum fraction $z_{\rm T}=p_{\rm T}^{\rm assoc}/p_{\rm T}^{\rm trig}$ of the recoiling parton, where the suppression is stronger~\cite{STAR:2016jdz}. Note that a harder trigger also strengthens the surface bias, which alone would increase the away-side path length. In both trigger intervals, the away-side $I_{\rm AA}$ values are similar in peripheral collisions, and the difference develops toward central collisions.

For $3<p_{\rm T}^{\rm assoc}<4$~GeV/$c$ in Fig.~\ref{fig:IAA_cent}, PYTHIA~8 Angantyr gives $I_{\rm AA}$ within about 6\% of unity for both near- and away-side yields with $4<p_{\rm T}^{\rm trig}<8$~GeV/$c$ over the full centrality range. For $8<p_{\rm T}^{\rm trig}<15$~GeV/$c$, the deviations are larger: the near-side $I_{\rm AA}$ is about 0.86 in the 40--60\% class and approaches unity in the 0--5\% class, while the away-side $I_{\rm AA}$ increases from about 0.94 to 1.07. Since Angantyr includes neither parton energy loss nor nuclear PDF effects, these deviations are most likely due to the event-activity selection, which correlates the centrality estimator with the activity of the hard process~\cite{Park:2025mbt,ALICE:2014xsp}. In the JETSCAPE simulation, the centrality classes are defined by the impact parameter in \trento\ and the hard scattering does not contribute to the centrality estimator. Thus, this selection bias is absent in the JETSCAPE results by construction. The selection effects predicted by Angantyr are much smaller than the away-side suppression predicted by JETSCAPE in central OO collisions. For $8<p_{\rm T}^{\rm trig}<15$~GeV/$c$ and $3<p_{\rm T}^{\rm assoc}<4$~GeV/$c$, Angantyr gives an away-side $I_{\rm AA}$ of about 1.07 in the 0--5\% class, while JETSCAPE gives 0.78.

The $I_{\rm AA}$ suppression is smaller in OO collisions than in central Pb--Pb collisions~\cite{ALICE:2011gpa} (Pb--Pb data not shown in the plot). For the matched trigger interval $8<p_{\rm T}^{\rm trig}<15$~GeV/$c$, ALICE finds an away-side $I_{\rm AA}\approx 0.6$ in 0--5\% central Pb--Pb collisions at $\sqrt{s_{\rm NN}}=2.76$~TeV~\cite{ALICE:2011gpa}, while JETSCAPE predicts $I_{\rm AA}\approx 0.78$ in OO collisions for the same centrality class. The weaker suppression is consistent with the smaller size and shorter lifetime of the medium in OO collisions, already indicated by the charged-hadron and charged-jet $R_{\rm AA}$ in Fig.~\ref{fig:raa_figures}.

Figure~\ref{fig:IAA_assoc} shows $I_{\rm AA}$ as a function of $p_{\rm T}^{\rm assoc}$ in the 0--5\% central OO collisions from the JETSCAPE simulation. The left panel shows the trigger interval $4<p_{\rm T}^{\rm trig}<8$~GeV/$c$ and the right panel shows $8<p_{\rm T}^{\rm trig}<15$~GeV/$c$. For $4<p_{\rm T}^{\rm trig}<8$~GeV/$c$, the away-side $I_{\rm AA}$ is 0.62--0.83 and increases modestly with $p_{\rm T}^{\rm assoc}$, while the near-side $I_{\rm AA}$ is 0.89--1.04. For $8<p_{\rm T}^{\rm trig}<15$~GeV/$c$, the away-side $I_{\rm AA}$ is 0.78--0.87 and the near-side $I_{\rm AA}$ stays within 6\% of unity. PYTHIA~8 Angantyr gives $I_{\rm AA}$ close to unity on both the near and away sides for $4<p_{\rm T}^{\rm trig}<8$~GeV/$c$. For $8<p_{\rm T}^{\rm trig}<15$~GeV/$c$, the away-side $I_{\rm AA}$ from Angantyr increases with $p_{\rm T}^{\rm assoc}$ and lies above unity by about four standard deviations in the highest $p_{\rm T}^{\rm assoc}$ interval, whereas the near-side $I_{\rm AA}$ remains consistent with unity within about two standard deviations. Since Angantyr includes no parton energy loss, this enhancement is most likely caused by the event-activity selection rather than by any medium-induced effects~\cite{Park:2025mbt}. The Angantyr results indicate the size of the selection effects expected in measurements that use forward event-activity classes to classify the events.

The away-side $I_{\rm AA}$ stays below unity because the recoiling parton loses energy while traversing the medium. The energy lost by that parton should return as softer fragments, so the away-side yield is expected to be enhanced at low $p_{\rm T}^{\rm assoc}$ and depleted at high $p_{\rm T}^{\rm assoc}$. The preliminary ALICE measurement follows this pattern~\cite{Mallick:2026dti}. Below $p_{\rm T}^{\rm assoc}\sim 2$~GeV/$c$ the away-side yield is enhanced relative to pp, and at higher $p_{\rm T}^{\rm assoc}$ it decreases and falls below unity. In the most central Pb--Pb collisions the away side is also enhanced at low $p_{\rm T}^{\rm assoc}$, reaching $I_{\rm AA}\approx 5$ for a neutral-pion trigger with $8<p_{\rm T}^{\rm trig}<16$~GeV/$c$ in the 0--10\% class~\cite{ALICE:2016gso}, while above $3$~GeV/$c$ the suppression is strongest, with $I_{\rm AA}\approx 0.6$ for $8<p_{\rm T}^{\rm trig}<15$~GeV/$c$~\cite{ALICE:2011gpa}. JETSCAPE produces no such enhancement below $\sim 2$~GeV/$c$: the calculated away-side yield is most suppressed at the lowest associated momentum, so its $p_{\rm T}^{\rm assoc}$ dependence does not follow the measurement. The calculation includes no bulk particlization, and the hole hadrons are excluded from the $I_{\rm AA}$ calculation (Sec.~\ref{sec:jetscape}), so the soft medium response that may contribute at low $p_{\rm T}^{\rm assoc}$ is not fully described.

The same near-side $I_{\rm AA}$ pattern is seen in both Fig.~\ref{fig:IAA_cent} and Fig.~\ref{fig:IAA_assoc}. In central Pb--Pb collisions, ALICE observes a near-side enhancement ($I_{\rm AA}\approx 1.2$) at low $p_{\rm T}^{\rm assoc}$ that weakens toward unity at higher $p_{\rm T}^{\rm assoc}$, attributed primarily to a softened fragmentation function in the presence of the QGP and a trigger bias toward harder parent partons after energy loss~\cite{ALICE:2011gpa}. A similar, but weaker, low-$p_{\rm T}$ near-side enhancement is seen in the preliminary OO measurement, with $I_{\rm AA}$ approaching unity at higher associated momentum~\cite{Mallick:2026dti}. In the JETSCAPE OO collisions, by contrast, the near-side $I_{\rm AA}$ stays close to unity across the centrality and associated-$p_{\rm T}$ ranges studied here, and the near-side enhancement seen in the preliminary OO measurement, including the soft associated enhancement below $\sim 2$~GeV/$c$, is not reproduced by JETSCAPE.


\section{Summary}
\label{sec:summary}

Calculations of parton energy loss in OO collisions at \(\sqrt{s_{\rm NN}}=5.36\)~TeV within the JETSCAPE framework are presented. The nuclear modification factors, \(R_{\rm AA}\), of charged hadrons and charged jets are found to be below unity, indicating suppression of their yields relative to the pp collision baseline. The suppression exhibits a centrality-dependent hierarchy, increasing from peripheral to central collisions. In the most central OO events, it reaches a level comparable to that measured in peripheral Pb--Pb collisions at \(\sqrt{s_{\rm NN}}=5.02\)~TeV (Fig.~\ref{fig:raa_pbpb}). The ordering with centrality and system size follows the path length and the lifetime available for jet--medium interactions.

The modification of per-trigger associated yields, \(I_{\rm AA}\), provides complementary information on these interactions through the two sides of the dihadron correlation. The away-side yield, associated with the recoiling parton traversing the medium, exhibits suppression that increases from peripheral to central collisions. This suppression gradually weakens toward unity at higher trigger and associated-particle transverse momenta, where the energy lost in the short-lived OO medium represents a smaller fraction of the parton energy. The near-side yield remains close to the pp reference because the trigger preferentially selects partons produced near the surface and directed outward, which undergo relatively little energy loss before fragmenting. The near-side enhancement seen in the preliminary OO measurement is not reproduced. Together, the suppression of inclusive hadron and jet yields and the away-side suppression in dihadron correlations are, in this model, the pattern expected from path-length-dependent parton energy loss. The minimum-bias charged-hadron \(R_{\rm AA}\) lies above the CMS measurement by 0.08--0.09 for \(8<p_{\rm T}<30\)~GeV/\(c\) (Fig.~\ref{fig:raa_pbpb}).

The present framework does not describe the soft associated-yield enhancement reported by ALICE. This region is outside the scope of the current calculation, which focuses on hard parton fragmentation and does not include bulk particlization; moreover, the hadrons associated with the negative-energy response (holes) are excluded from the \(I_{\rm AA}\) calculation. Consequently, the comparison with experimental dihadron-correlation measurements is most direct at higher associated-particle transverse momenta, where hard fragmentation dominates. OO collisions thus provide an opportunity to investigate path-length-dependent jet quenching in a medium that is substantially smaller and shorter-lived than that produced in large heavy-ion collisions. 



\begin{acknowledgments}
K.L. and E.-J.K. are supported by the National Research Foundation of Korea (NRF) under Grant No.~\mbox{RS-2008-NR007226}. We also acknowledge technical support from KIAF administrators at KISTI.
N.M. and D.J.K. are supported by the Academy of Finland through the Center of Excellence in Quark Matter (Grant Nos. 346328, 380657). S.P. gratefully acknowledges support from the Hungarian National Research, Development and Innovation Office (NKFIH) under Contract Nos. NKFIH NKKP ADVANCED\_25 K153456, 2025-1.1.5-NEMZ\_KI-2025-00005, and 2024-1.2.5-TET-2024-00022. N.M. and S.P. also acknowledge the Wigner Scientific Computing Laboratory (WSCLAB) in Budapest, Hungary, for allocating computational resources for this study. 
\end{acknowledgments}

\bibliography{refs}

\end{document}